%% file: main.tex
\pdfoutput=1
\documentclass[letterpaper,twocolumn,10pt]{article}
\PassOptionsToPackage{hyperfootnotes=false}{hyperref}
\usepackage{usenix2019_v3}

\usepackage{amsmath,amssymb}
\usepackage{graphicx}
\usepackage{capt-of}
\usepackage{booktabs}
\usepackage{colortbl}
\usepackage{multirow}
\usepackage{placeins} 
\newcolumntype{R}[1]{>{\raggedleft\arraybackslash}p{#1}}

\makeatletter
\def\rs@secbefore{-2.7ex plus -1ex minus -.2ex}
\def\rs@subsecbefore{-2.1ex plus -.5ex minus -.2ex}
\renewcommand\section{\@startsection{section}{1}{\z@}%
  {\rs@secbefore}{1.7ex plus .2ex}{\reset@font\large\bf}}
\renewcommand\subsection{\@startsection{subsection}{2}{\z@}%
  {\rs@subsecbefore}{1.35ex plus .2ex}{\reset@font\large\bfseries}}
\renewcommand\subsubsection{\@startsection{subsubsection}{3}{\z@}%
  {-2.0ex plus -.5ex minus -.2ex}{1.0ex plus .2ex}{\reset@font\normalsize\bfseries}}
\renewcommand\paragraph{\@startsection{paragraph}{4}{\z@}%
  {1.35ex plus .35ex minus -.2ex}{-1em}{\reset@font\normalsize\bfseries}}
\makeatother
\AtBeginDocument{%
  \setlength{\abovedisplayskip}{6pt plus 2pt minus 2pt}%
  \setlength{\belowdisplayskip}{6pt plus 2pt minus 2pt}%
  \setlength{\abovedisplayshortskip}{3.5pt plus 1pt minus 1pt}%
  \setlength{\belowdisplayshortskip}{3.5pt plus 1pt minus 1pt}%
}
\begin{document}
\raggedbottom 

\date{}

\title{\Large \bf TeleServe: Serving Interactive Action-Conditioned World
  Models for Fast Visual Responses}

\newif\ifanonymoussubmission
\anonymoussubmissionfalse
\ifanonymoussubmission
  \author{{\rm Paper \#N}}
\else
  \author{%
    {\rm Wenbin Li\thanks{Work done during an internship at TeleAI.}\thanks{Equal contribution.}},
    {\rm Hao Du\footnotemark[2]},
    {\rm Yuankai Fan\footnotemark[2]},
    {\rm Zuoxin Li},
    {\rm Jiawei Shao},
    {\rm Xuelong Li\thanks{Corresponding author.}}\\[0.25em]
    {\normalsize\rm Institute of Artificial Intelligence, China Telecom (TeleAI)}%
  }
\fi

\maketitle

\begin{abstract}

Autoregressive diffusion transformers (AR-DiTs) enable interactive world models by generating successive video chunks conditioned on user actions and updating persistent temporal state, which requires serving systems to maintain continuous playback while providing low-latency visual responses to user actions.
Existing streaming serving systems optimize playback continuity while overlooking the low-latency action responses required by interactive world models. We refer to this mismatch as \emph{action-blind serving}, where serving decisions prioritize playback deadlines over timely visual responses to newly arrived actions. Thus, we propose \textbf{TeleServe}, a streaming serving system for interactive action-based world models that targets the Pareto frontier between throughput and action responsiveness while maintaining continuous playback. TeleServe bounds each session's playout lookahead with a \emph{slack budget} to prevent stale-buffer buildup, decouples denoising from cache writing to keep state maintenance off the current response's critical path, and combines cost-aware placement with step-boundary reselection to serve urgent actions promptly. Within denoising, BubbleBatch coordinates a compute pipeline and a preparation pipeline to hide per-job setup behind active DiT steps while batching compatible cache-writing work across sessions. Compared with the best of SlackServe, TurboServe, and FIFO per workload, TeleServe raises per-session throughput by 1.07--1.57$\times$ and cuts p95 visible action-to-frame latency by 1.20--1.40$\times$ on five workloads and 44.3$\times$ on the longest trace.
\end{abstract}

\input{sections/01-introduction}
\input{sections/02-background}

\input{sections/03-design}
\input{sections/04-evaluation}
\input{sections/06-discussion}
\input{sections/05-related-work}
\input{sections/07-conclusion}

\bibliographystyle{plain}
\bibliography{references}

\end{document}

%% file: sections/01-introduction.tex
\section{Introduction}
\label{sec:introduction}
\emergencystretch=2em

Video generation is moving from offline synthesis toward online interaction. Offline models generate a long clip through a single, computationally expensive process, requiring users to wait for the complete video, but fall short in settings that must respond to inputs as they arrive. Recently, interactive action-based world models have been proposed to build an action-conditioned, controllable visual world, where successive frames remain temporally coherent and evolve in response to user actions, which requires low-latency responses to these actions~\cite{wu2024ivideogpt,chen2025interactiveworldmodels,jiang2026abotworld,yang2026longlive,shin2026motionstream}.

\begin{figure*}[t]
  \centering
  \includegraphics[width=\textwidth]{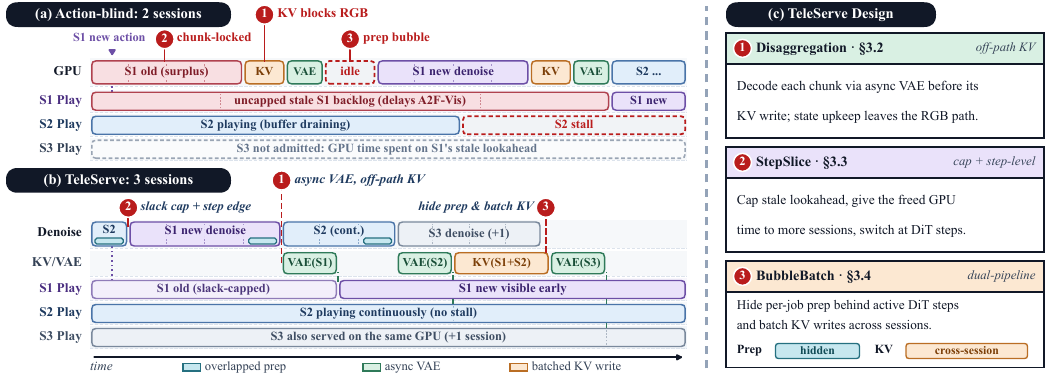}
  \caption{
  Action-blind serving vs.\ TeleServe on the same GPU. (a)~A deep S1 backlog is misplaced, not spare, capacity: the GPU extends S1's stale lookahead while S2 runs dry and S3 cannot be admitted; \texttt{S1 new} waits behind the backlog, \textbf{(1)}~phase coupling, \textbf{(2)}~chunk-locked scheduling, and \textbf{(3)}~prep bubbles. (b)~TeleServe caps S1's slack and resolves (1)--(3): \texttt{S1 new} appears early, and the reclaimed GPU time keeps S2 playing and serves a third session. (c)~Mechanisms (\S\ref{sec:disagg}--\S\ref{sec:bubblebatch}).}
  \label{fig:intro-problem}
\end{figure*}

Prior diffusion serving systems have extended video generation from offline clips to live streams~\cite{ye2026genserve,jiang2026turboserveservingstreamingvideo,xia2026adaptiveresourcemanagementquality}. To prevent playback stalls across concurrent users, systems such as TurboServe~\cite{jiang2026turboserveservingstreamingvideo} and SlackServe~\cite{xia2026adaptiveresourcemanagementquality} focus on generation throughput and playback continuity, buffering generated chunks ahead of the viewer and prioritizing streams closest to running dry. While effective for passive video streaming, interactive action-conditioned world models require every new user action to appear on screen quickly. Under existing designs, however, keeping deep buffers ahead of playback creates severe visual lag: when serving ABot-World-0 across 24 sessions on four H100 GPUs, TurboServe and SlackServe keep video flowing yet leave users waiting 5.7--61.2\,s at the median (73.1--276.4\,s at p95) on a realistic interactive trace before a new action becomes visible---even though the responding chunk finishes generating in roughly one second---and still incur 2.0--4.2\,s p95 visible response delay on short steady traces.

We refer to this mismatch as \emph{action-blind serving}: scheduling optimizes playback continuity without capping stale buffered video or minimizing how long a new action waits to be seen. A deep backlog is not spare capacity: GPU time spent extending one session's stale lookahead is taken from draining or unadmitted sessions, so capping it improves both responsiveness and throughput. As illustrated in Figure~\ref{fig:intro-problem}(a), three execution bottlenecks compound this delay: \textbf{(1)~\emph{phase coupling}} binds denoising (which produces playable frames) with cache writing (which updates state for subsequent chunks) on one completion path, so state maintenance stalls the current visual output; \textbf{(2)~\emph{coarse scheduling}} prioritizes streams or whole chunks by playback slack rather than rescheduling urgent actions at individual DiT step boundaries; and \textbf{(3)~\emph{execution bubbles}} leave GPUs idle during per-chunk preparation and state transfers while serializing state maintenance one stream at a time~\cite{ye2026genserve,jiang2026turboserveservingstreamingvideo,xia2026adaptiveresourcemanagementquality}.

Thus, we present \textbf{TeleServe}, a streaming serving system for interactive world models that targets the Pareto frontier between throughput and action responsiveness while maintaining continuous playback. TeleServe caps each session's playout lookahead with a \emph{slack budget} so newly arrived actions do not wait behind stale buffered video, while sustaining high generation throughput across concurrent sessions.

The proposed {TeleServe} comprises three components---\emph{Interactive Disaggregation}, \emph{StepSlice}, and \emph{BubbleBatch}---that address the three limitations above. First, \emph{Interactive Disaggregation} logically decouples denoising from cache writing via independent completion events and queues. Denoising passes its output latent to asynchronous VAE decoding without waiting for cache writing, which updates the temporal state off the current response's critical path using paged state transfer. Second, \emph{StepSlice} schedules individual execution steps at the boundary of each completed DiT forward. A global planner assigns chunk jobs to workers based on estimated completion time, memory requirements, state-transfer cost, and owner affinity. Each worker independently reschedules its ready steps without a global barrier, allowing newly arrived actions to be served at step boundaries without waiting for an entire chunk to complete. Third, \emph{BubbleBatch} coordinates a compute pipeline and a preparation pipeline within the denoising stage to overlap per-job setup and state transfers with active DiT invocations, and batches compatible cache-writing jobs from different sessions into one invocation.

We compare TeleServe with SlackServe, TurboServe, and FIFO under the same model, hardware, and workload settings across six traces with 24 sessions on four H100 GPUs (\S\ref{sec:eval-e2e}). TeleServe achieves 1.07--1.57$\times$ the per-session throughput of the highest-throughput baseline on each workload. Visible action-to-frame latency (A2F-Vis) ends when the responding chunk begins playback. Compared with the lowest-latency baseline on each workload, TeleServe reduces p95 A2F-Gen by 1.36--2.01$\times$ and p95 A2F-Vis by 1.20--1.40$\times$ on five workloads, and cuts p95 A2F-Vis by 44.3$\times$ on \texttt{realistic}, where baseline p95 A2F-Vis reaches 73.1--276.4\,s as responses wait behind buffered video. TeleServe preserves playback continuity with comparable quality, and further analysis shows how stage decoupling, step-level scheduling, and dual-pipeline orchestration reduce response-critical delays.

Our contributions are summarized as follows:
\begin{list}{\textbullet}{%
  \setlength{\leftmargin}{1.1em}%
  \setlength{\labelwidth}{.6em}%
  \setlength{\labelsep}{.4em}%
  \setlength{\topsep}{3pt}%
  \setlength{\partopsep}{0pt}%
  \setlength{\parsep}{0pt}%
  \setlength{\itemsep}{1pt}}
  \item We present \textbf{TeleServe}, a streaming serving system for
  interactive action-conditioned world models that jointly optimizes
  throughput and action responsiveness, targeting the Pareto
  frontier between these objectives while maintaining continuous
  playback.
  \item The proposed \emph{Interactive Disaggregation} and \emph{StepSlice} reduce action-response latency. Interactive Disaggregation separates denoising from cache writing, keeping state maintenance off the current response's critical path, while StepSlice pairs cost-aware placement with step-boundary reselection so urgent work advances at the next DiT step without waiting for a full chunk.
  \item We introduce \emph{BubbleBatch} to improve serving throughput. BubbleBatch coordinates a compute pipeline and a preparation pipeline within denoising to overlap per-job preparation with active DiT steps, and dynamically batches compatible cache-writing jobs across sessions.
\end{list}

%% file: sections/02-background.tex
\section{Background and Motivation}
\label{sec:background}

\subsection{Interactive World Model Execution}
\label{sec:background-execution}

Interactive action-conditioned world models generate video through successive
state transitions~\cite{chen2025interactiveworldmodels,jiang2026abotworld}.

Within each session, the current action and persistent temporal state determine
the next video chunk and the state used by subsequent generation. Given state
$s_t$ and action $a_t$, a transition produces a chunk $y_t$ and the next state
$s_{t+1}$:
\[
(y_t,s_{t+1}) = F(s_t,a_t).
\]
Reusing the updated state preserves temporal coherence and establishes a causal
dependency between successive chunks.

In ABot~\cite{jiang2026abotworld}, each transition comprises iterative denoising,
VAE decoding, and cache writing. Each denoising step after the first refines
the latent produced by the preceding step. Two operations consume the final
latent: VAE decoding produces RGB frames, and cache writing runs a forward pass
on the clean latent to update the key-value cache (also called a
\emph{refresh} pass) used by subsequent generation. These two endpoints serve
different roles and can complete at different times: RGB readiness makes the
current chunk playable, whereas state commit satisfies the next chunk's causal
dependency. Across sessions, the runtime interleaves independent work on shared
GPUs, preserving per-chunk step order.

\subsection{Serving Objectives and Scheduling}
\label{sec:background-objectives}

Interactive serving places these state transitions in a visual feedback loop.
Users choose actions based on the current visual state and adjust subsequent
actions after observing the resulting video. Response delay therefore includes
both generation and playback. To absorb variation in generation time, the
service buffers video ahead of the current playback position, or \emph{playhead}.
The duration of this buffer is playback lookahead, also termed \emph{playout
slack}~\cite{xia2026adaptiveresourcemanagementquality}. In ordered playback,
buffered chunks sustain playback under earlier actions and delay when a new
action's response appears; conversely, flushing unplayed buffered chunks and
rolling back KV state on each input wastes completed GPU work and risks stalls
while replacement video generates.

Serving interactive world models thus separates video supply from visual
responsiveness. Per-session throughput and quality-weighted continuity (Q-CPR)
capture smooth delivery, whereas action-response latency measures how quickly a
user observes a new action's effect, both when the responding chunk becomes
RGB-ready (A2F-Gen, and TTFC for the first chunk) and when its first frame
starts ordered playback (A2F-Vis; \S\ref{sec:eval-metrics}). Optimizing
throughput and continuity alone is insufficient when buffered chunks delay
visual feedback.

Admission, placement, and priority scheduling connect these objectives to
execution. Admission determines when a pending action enters generation;
placement assigns its work to a worker; and priority scheduling selects the next
ready operation. Chunk boundaries permit decisions between generations, while
completed DiT steps permit reselection within an unfinished chunk. SlackServe
uses these boundaries to apply priorities based on playout
slack~\cite{xia2026adaptiveresourcemanagementquality}. The boundary determines
when the scheduler can reconsider its choice; the priority policy determines
which ready job runs next and which actions continue to wait for execution.

\subsection{Motivation}
\label{sec:motivation}

\begin{figure}[t]
  \centering
  \includegraphics[width=\columnwidth]{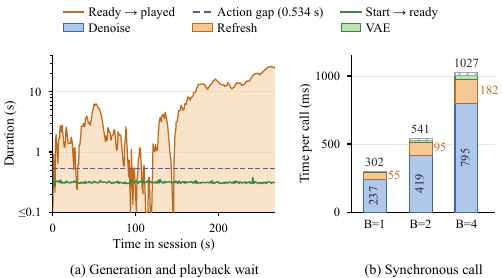}
  \caption{
  Generation time, playback waiting, and cache-writing overhead. (a) Per-chunk generation time (green) and wait from RGB readiness to ordered playback (orange) for one FIFO session on \texttt{realistic}; the dashed line marks the median action interval across sessions. (b) Stage times per synchronous ABot call, where cache writing (Refresh in the legend) accounts for 17.5--18.2\% of the call time.}
  \label{fig:motivation}
\end{figure}

\paragraph{Coupled output and state completion.}
\label{sec:motivation-completion}
VAE decoding produces the current visual output, while cache writing prepares
the temporal state for subsequent generation; coupling them under one
completion barrier holds back playable RGB frames until state maintenance
finishes. In ABot's synchronous reference integration, four denoising steps,
cache writing, and VAE decoding run in sequence. On H100 GPUs across batch
sizes of 1, 2, and 4 chunk jobs (3, 6, and 12 latent rows), cache writing takes
55.1, 94.9, and 182.0\,ms on average, or 17.5--18.2\% of the call time before
RGB frames are returned (Figure~\ref{fig:motivation}(b)). Across 72 paired
checks (168 chunks), decoding the clean latent before vs.\ after cache writing
yields bitwise-identical RGB frames while updating KV entries, showing cache
writing delays an independent output.

To quantify this separation under live multi-session load, we instrument a
phase-execution replay serving 24 sessions of \texttt{mixed\_nonstationary} on
four H100 GPUs. Across 7,930 post-warmup jobs, RGB becomes available before
cache commit in 7,661 jobs (96.6\%), with a mean gap of 105.6\,ms and a p95 of
229.4\,ms. This gap motivates \emph{Interactive Disaggregation}
(\S\ref{sec:disagg}), which releases RGB output independently while preserving
causal state dependencies for future chunks.

\paragraph{Coarse scheduling priorities.}
\label{sec:motivation-scheduling}
Playback-oriented priorities direct resources toward sessions approaching
buffer exhaustion. Buffered chunks sustain continuity under earlier actions,
but under ordered playback they delay a new action's visual response even after
generation has finished. \emph{Action-blind serving} prioritizes video supply
without explicitly minimizing that response delay: even when a completed DiT
call permits reselection, a slack-based policy can favor a session with little
buffered video over another whose action has waited longer.

Figure~\ref{fig:motivation}(a) illustrates this wait for one session in a FIFO
baseline replay of the 24-session \texttt{realistic} workload. Generating a
chunk takes about 0.31\,s in the plotted session, while the median interval
between successive actions across sessions is 0.53\,s; for 57.5\% of answered
actions with a fully observed follow-up window (8,855 of 15,402), another
action arrives while the responding job is still executing. Across 15,429
answered actions, the median wait from RGB readiness to playback reaches
5.61\,s. Even under a slack budget in the instrumented phase-execution
replay, playback waiting averages 514\,ms (widening p95 latency from 1.16\,s
A2F-Gen to 1.69\,s A2F-Vis), and multiple jobs are simultaneously ready at
1,190 of 16,748 denoise dispatch decisions (7.1\%). These frequent reselection
opportunities motivate \emph{StepSlice} (\S\ref{sec:stepslice}), which
incorporates both playback lookahead and pending actions at completed DiT
boundaries.

\paragraph{Execution bubbles.}
\label{sec:motivation-execution}
Before an admitted job reaches its first DiT call, it incurs preparation and
state-movement overhead averaging roughly 68\,ms for responding jobs in the
instrumented replay (encompassing state handoff and worker-local setup).
Starting preparation only after the preceding call finishes exposes execution
bubbles between GPU invocations, whereas overlapping preparation with an
outstanding DiT call hides much of this latency across independent ready jobs.
\emph{BubbleBatch} (\S\ref{sec:bubblebatch}) overlaps preparation with active
DiT execution across admitted jobs and batches compatible cache writing.

%% file: sections/03-design.tex
\section{TeleServe Design}
\label{sec:design}

\begin{figure}[t]
  \centering
  \includegraphics[width=\columnwidth]{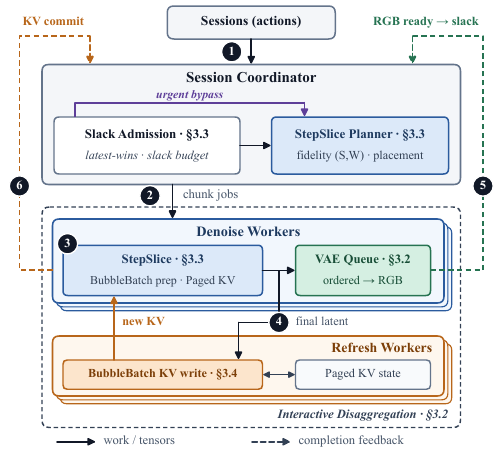}
  \caption{
  TeleServe system overview. Badges (1)--(6) follow one chunk job from action intake to cache-writing commit, and VAE queues share the denoise GPUs.}
  \label{fig:playhead_overview}
\end{figure}

TeleServe combines session-level admission and placement with worker-local
execution (Figure~\ref{fig:playhead_overview}). After an overview of the
runtime architecture and job lifecycle (\S\ref{sec:design-concepts}), we detail
its three core components: \emph{Interactive Disaggregation}
(\S\ref{sec:disagg}), \emph{StepSlice} (\S\ref{sec:stepslice}), and
\emph{BubbleBatch} (\S\ref{sec:bubblebatch}).

\subsection{System Overview}
\label{sec:design-concepts}

\paragraph{Core concepts and architecture.}
Each session tracks pending actions, temporal state, and playback progress. A
\emph{chunk job} executes one transition at fidelity $(S,W)$ (step count $S$,
temporal window $W$), whose three sibling latent rows in ABot advance together
to produce twelve RGB frames. GPU workers form \emph{denoise} and
\emph{refresh} (cache-writing) pools (disjoint by default or shared), each
retaining paged session KV history at its current \emph{state owner}; running
elsewhere incurs a state transfer. A centralized \emph{session coordinator}
tracks actions, ownership, and \emph{playout slack} (estimated lookahead from
RGB readiness and logical playback), selecting $(S,W)$ under memory limits and
enforcing \emph{slack-bounded admission}: ordinary continuations wait when
playout slack exceeds the nominal \emph{slack budget} $\tau_{\mathrm{nom}}$,
changed-action jobs use a post-action budget $\tau_{\mathrm{act}}$, and
\emph{response-critical} jobs (first action and post-pause resumes) bypass the
hold with denoise priority. Shared phase queues place jobs across workers,
local workers schedule ready steps independently, and asynchronous VAE queues
preserve per-session decode history and order at a fixed \emph{decoder owner}.

\paragraph{End-to-end lifecycle.}
\label{sec:design-workflow}
Following badges (1)--(6) in Figure~\ref{fig:playhead_overview}, the
coordinator assigns initial phase owners under memory budgets and initializes
conditioning and decoder state. Incoming actions enter a single pending slot
with \emph{latest-wins} replacement while an earlier transition runs (1). Once
session state is ready and no prior transition is active, the coordinator
checks the pending job against the slack budget, selects $(S,W)$, and
dispatches it to a denoise worker, reserving capacity and installing required
state (2). The denoise worker advances steps at DiT boundaries (3) and routes
the final clean latent to both the VAE queue and refresh pool (4). Decoding
reports RGB readiness independently to update the playout timeline (5), while
cache-writing commit unblocks the next job's admission (6); either event may
arrive first, and measured timings update cost estimates.

\subsection{Interactive Disaggregation}
\label{sec:disagg}

\begin{figure}[t]
  \centering
  \includegraphics[width=\columnwidth]{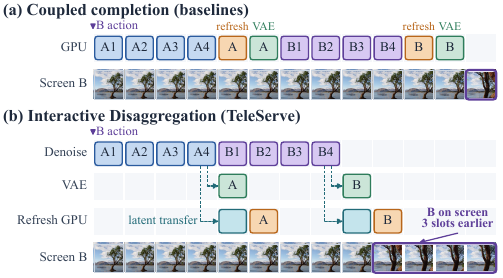}
  \caption{
  Interactive Disaggregation. Job B answers a new action on one denoise GPU. (a) A baseline finishes A's cache writing (refresh) and decoding before B starts; (b) B starts denoising without waiting for A's cache writing or decoding to finish, and B's frames appear three slots earlier.}
  \label{fig:disaggregation-flow}
\end{figure}

\paragraph{Phase pools and state ownership.}
\label{sec:disagg-pools}
Interactive Disaggregation separates RGB completion from cache writing
logically via independent queues and completion events, and optionally
isolates them physically across disjoint denoise and refresh GPU worker pools
without a global phase barrier. Denoise workers iteratively generate the
current clean latent, while refresh workers execute the cache-writing forward
pass to prepare the next chunk's state. Retaining paged KV history at both
owners enables cross-chunk reuse (averaging ${\sim}1.0$\,GiB per session and
${\sim}2.41$\,GiB at $W{=}18$, so adaptive windows and memory budgets keep 24
sessions comfortably within an 80\,GiB refresh GPU), while pinning decoder
history to each session's initial denoise worker incurs only a lightweight
final-latent transfer back to the fixed decoder owner. Logical decoupling and
asynchronous handoff drive the primary gains, while physical pool separation
optionally isolates tail latency on response-critical jobs
(\S\ref{sec:stepslice-placement}).

\paragraph{Independent output and state completion.}
\label{sec:disagg-handoff}
After the final denoising step, the denoise worker sends the clean latent to
the refresh owner and enqueues it for local VAE decoding (or forwards it to the
fixed decoder owner if different), preserving per-session chunk order. Decoding
completion immediately reports RGB readiness and releases the chunk without
waiting for cache-writing commit. Meanwhile, the refresh worker reuses resident
history to write updated KV entries, which the denoise owner imports and
commits to satisfy the next job's causal dependency. Letting
$t^{\mathrm{den}}_{u,k}$ denote the denoising completion time of chunk $k$ for
session $u$, with VAE decode time $T^{\mathrm{vae}}_{u,k}$, cache-writing path
time $T^{\mathrm{ref}}_{u,k}$, and next-action arrival $t^{\mathrm{act}}_{u,k+1}$,
Interactive Disaggregation decouples RGB release from successor eligibility:
\begin{equation}
\begin{aligned}
  t^{\mathrm{rgb}}_{u,k} &= t^{\mathrm{den}}_{u,k} + T^{\mathrm{vae}}_{u,k}, \\
  t^{\mathrm{elig}}_{u,k+1} &= \max\!\big(t^{\mathrm{den}}_{u,k} + T^{\mathrm{ref}}_{u,k},\; t^{\mathrm{act}}_{u,k+1}\big).
\end{aligned}
  \label{eq:disagg-events}
\end{equation}
The coordinator tracks both events independently, and either may complete
first. In
Figure~\ref{fig:disaggregation-flow}(a), a coupled baseline finishes job A's
cache writing and decoding before job B starts; in
Figure~\ref{fig:disaggregation-flow}(b), B begins denoising immediately and its
frames appear three slots earlier. When placement selects a different phase
owner, the runtime asynchronously transfers retained KV history and generation
cursors before execution while a job's denoising steps stay on one worker,
letting other sessions progress during migration; the transfer and
transient-memory costs enter StepSlice's placement decisions.

\subsection{StepSlice: Step-Boundary Scheduling}
\label{sec:stepslice}

\begin{figure}[t]
  \centering
  \includegraphics[width=\columnwidth]{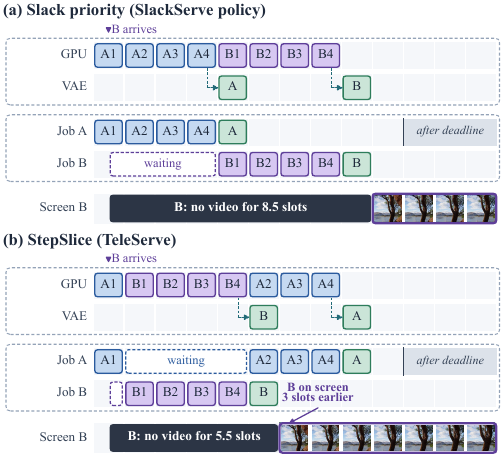}
  \caption{
  StepSlice. Session B becomes ready during step A1 on one denoise worker: (a) slack priority keeps B waiting for all of A; (b) StepSlice runs B after A1 while A meets its deadline.}
  \label{fig:stepslice-timeline}
\end{figure}

\paragraph{Playback-aware admission and placement.}
\label{sec:stepslice-placement}
StepSlice combines global fidelity selection and cost-aware phase placement
with local step-boundary scheduling. Startup pool partitioning uses measured
phase service rates and session-state budgets. For each state-ready pending job
$j$ of session $u$, the coordinator estimates session playout slack
$\hat{L}_u(t) = \max(0, t^{\mathrm{end}}_u - t^{\mathrm{head}}_u)$ from its
RGB-ready horizon $t^{\mathrm{end}}_u$ and logical playhead $t^{\mathrm{head}}_u$,
and admits $j$ iff it is response-critical or satisfies the slack-bounded
admission rule
\begin{equation}
  \hat{L}_u(t) \le \tau(j), \quad
  \tau(j) =
  \begin{cases}
    \tau_{\mathrm{nom}}, & \text{ordinary continuation,} \\
    \tau_{\mathrm{act}}, & \text{changed action.}
  \end{cases}
  \label{eq:slack-admit}
\end{equation}
For each admitted job, the coordinator evaluates feasible fidelity pairs
$(S,W)$ within GPU memory budgets against candidate phase owners $(w_D, w_R)$.
Using rolling phase-time measurements, it predicts RGB completion time
\begin{equation}
\begin{aligned}
  \widehat{T}_{\mathrm{rgb}}(j, w_D, S, W) &= \max\!\big(\widehat{T}_{\mathrm{q}}(w_D),\; \widehat{T}_{\mathrm{xfer}}(j, w_D)\big) \\
  &\quad + \widehat{T}_{\mathrm{den}}(S,W) + \widehat{T}_{\mathrm{vae}},
\end{aligned}
  \label{eq:cost-model}
\end{equation}
alongside refresh-path commit time (including $\widehat{T}_{\mathrm{q}}(w_R)$
and KV return handoff). Fixing the signed delay budget at admission $t_{\mathrm{adm}}$
to $D(j)=\hat{L}_u(t_{\mathrm{adm}})$ for ordinary continuations,
$D(j)=\min(\hat{L}_u(t_{\mathrm{adm}}),\tau_{\mathrm{act}}-a_u(t_{\mathrm{adm}}))$
for changed actions of waiting age $a_u\ge 0$ (non-increasing in $a_u$), and
$D(j)=\tau_{\mathrm{nom}}$ for response-critical startups, it selects $(S,W)$ to
maximize $q(S,W)$ subject to $\widehat{T}_{\mathrm{rgb}} \le D(j)$, falling back
to $\arg\min_{(S,W)} \widehat{T}_{\mathrm{rgb}}$ when infeasible; $(S,W)$ stays
fixed during execution. Shared denoise queues place ordinary jobs in deadline
order by lexicographically minimizing predicted lateness, service time, and copy
cost $\widehat{T}_{\mathrm{xfer}}$ (refresh queues minimize predicted commit
time and copy cost; ties break by owner affinity), while routing
response-critical jobs first to workers with lower urgent load and copy cost.

\paragraph{Response-aware step scheduling.}
\label{sec:stepslice-replan}
Locally, each denoise worker advances complete dependency groups (in ABot, one
job's three sibling latent rows attending to each other's K/V in one DiT call)
while retaining active latents, cursors, and temporal state between calls. With
at most one DiT call outstanding, the worker processes commands and transfer
completions during the call, updates the active cohort $\mathcal{R}$ upon
completion, and reselects the next group without kernel interruption. In
Figure~\ref{fig:stepslice-timeline}, whereas slack priority keeps newly ready
session B waiting for all of job A, reselection after A1 runs B first while A
resumes before its deadline. Response-critical groups run first in release
order; otherwise, given each group's fixed denoise deadline
$d_g = t_{\mathrm{adm}} + D(j) - \widehat{T}_{\mathrm{vae}}$ and preparation
readiness time $r_g$, the planner evaluates group permutations
$\pi \in S_{|\mathcal{R}|}$ ($|\mathcal{R}|! \le 720$ for $|\mathcal{R}|\le 6$,
using each group's remaining denoise steps) to lexicographically minimize
maximum predicted lateness $\max_{g\in\mathcal{R}}\max(0,C_g(\pi)-d_g)$ and
total completion time $\sum_{g\in\mathcal{R}} C_g(\pi)$, breaking ties by
earliest $d_g$. Because non-zero release times $r_g$ preclude static pure-EDD
ordering yet $|\mathcal{R}|\le 6$ keeps exact search negligible on the
asynchronous CPU path, the planner commits only the next ready call and replans
at every DiT boundary (\S\ref{sec:bubblebatch-denoise}).

\subsection{BubbleBatch: Phase-Specific Batching}
\label{sec:bubblebatch}

\begin{figure}[t]
  \centering
  \includegraphics[width=\columnwidth]{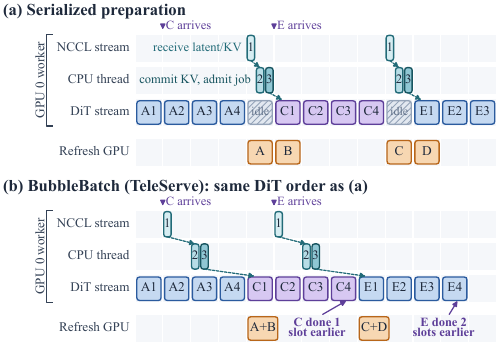}
  \caption{
  BubbleBatch. One slot represents approximately one DiT call on denoise GPU 0. Jobs B and D run on denoise GPU 1 in both panels and share the refresh GPU. (a) Serialized preparation leaves GPU 0 idle between calls. (b) Overlapping preparation with earlier calls fills the illustrated gaps on GPU 0, while compatible cache-writing jobs share an invocation on the refresh GPU.}
  \label{fig:bubblebatch-mechanisms}
\end{figure}

\paragraph{Overlapping preparation and execution.}
\label{sec:bubblebatch-denoise}
Within denoising, BubbleBatch uses dual-pipeline orchestration across two
coordinated execution pipelines to hide per-job setup behind compute. While the
main pipeline executes one job's three sibling rows in a DiT call, the
preparation pipeline readies another admitted job for the next step boundary:
receiving latent or KV pages over per-peer NCCL streams, committing returned
KV deltas or migrated state into paged KV, and initializing new jobs (window-span masking over retained paged KV blocks
without discarding full-window history, initial noise, action context, and step
schedule). Completion events guard input readiness and buffer reuse, and StepSlice selects
the next prepared group once the active DiT call finishes, preserving the step
scheduling boundary. Overlapping preparation time $T^{\mathrm{prep}}(j)$ of an
upcoming job $j$ with an in-flight DiT step of duration $T^{\mathrm{step}}(g)$
reduces the exposed inter-call GPU bubble to
\begin{equation}
  T^{\mathrm{bubble}}(j) = \max\!\big(0,\; T^{\mathrm{prep}}(j) - T^{\mathrm{step}}(g)\big),
  \label{eq:bubble-hide}
\end{equation}
and across multiple ready steps when $T^{\mathrm{prep}}(j) > T^{\mathrm{step}}(g)$.
Separate admission-credit, row-capacity, and slack-budget limits bound resident
state and queueing. In Figure~\ref{fig:bubblebatch-mechanisms}, overlapping preparation for C and E
under earlier calls removes GPU~0's idle gaps, finishing them one and two slots
earlier.

\paragraph{Cross-session cache-writing batching.}
\label{sec:bubblebatch-refresh}
Because each cache-writing job requires a single clean-latent forward pass
independent of other sessions, the refresh worker dynamically batches
compatible complete sibling groups from the current ready set under
row-capacity limits, with no minimum batch size or extra wait window so a
single job executes immediately. Projections and feed-forward layers process
the combined rows (a multiple of three), while attention uses each session's
own cache layout, history, and temporal window; action conditioning, cursors,
and state updates remain isolated per job. Afterward, each job's KV increment
returns to its denoise owner for an independent commit, unblocking its own
successor without waiting for other jobs in the batch (as illustrated by A and
B sharing one refresh invocation in Figure~\ref{fig:bubblebatch-mechanisms}(b)).
Because batch size affects both throughput and state-commit latency,
phase-time measurements indexed by window and physical row count continuously
update the cross-phase cost model, pricing phase queues, handoffs, and decoding
into fidelity and placement.

\section{Implementation}
\label{sec:implementation}

TeleServe is implemented in Python and PyTorch atop the open-source TeleFuser
streaming inference framework~\cite{telefuser2026}, using its ABot-World
pipeline. Asynchronous commands and completion events connect the coordinator
and GPU workers; the coordinator intervenes only at chunk admission and
completion boundaries, keeping step replanning and preparation overlap local to
each worker. Tensor handoffs use NCCL peer-to-peer operations on persistent
per-peer CUDA streams, guarded by CUDA events for input readiness and buffer
reuse. A paged GPU allocator manages fixed-size KV blocks per session,
isolating mutable histories across denoise and refresh owners while keeping VAE
decoder history pinned to each session's decoder owner. For cross-session cache-writing batches with heterogeneous windows $W$, the
refresh worker concatenates sibling latent rows across linear and feed-forward
layers while dispatching per-session KV layouts and active window spans to SDPA
attention.
Response-critical jobs share the denoise pool, and each job stays on its
assigned denoise worker across all denoising steps. All baselines run on the
same ABot-World weights and trace replay harness, retaining their native
scheduling/preemption policies under coupled single-pool phase execution
(\S\ref{sec:eval-setup} details evaluation settings).

%% file: sections/04-evaluation.tex
\section{Evaluation}
\label{sec:evaluation}

We evaluate TeleServe end-to-end across six workloads (\S\ref{sec:eval-e2e}),
analyze the slack-budget trade-off (\S\ref{sec:eval:slack-ceiling}), ablate
each core component (\S\ref{sec:eval:disaggregation}--\ref{sec:eval:bubblebatch}),
and test multi-node scaling (\S\ref{sec:eval:multi-node}).

\subsection{Experimental Setup}
\label{sec:eval-setup}

\paragraph{Platform and configuration.}
The main comparisons use four NVIDIA H100 GPUs and the same ABot-World-0 weights
($480\times 832$, BF16).
Each chunk comprises three sibling latent rows and produces twelve frames
for 12~FPS playback. TeleServe's phase runtime uses a 3:1 denoise:refresh
worker partition, six denoise admission slots per worker, and twelve latent
slots. Each denoising call advances the three rows of one job, whereas
refresh can batch compatible jobs across sessions. The default nominal and
post-action slack budgets are 0.30\,s and 0.80\,s, respectively. Unless noted,
single-node runs replay 24 session identities on four 80\,GiB H100 GPUs
(NVLink intra-node, RDMA inter-node), FPS is per session, and latencies are
p95 values in seconds. Bold and underlined mark the best and second-best values
(ranked at $\ge 11$~FPS/session for latency/Q-A2F in
Tables~\ref{tab:disaggregation-ablation}--\ref{tab:multi-node-eval}).

\begin{figure}[t]
  \centering
  \includegraphics[width=\columnwidth]{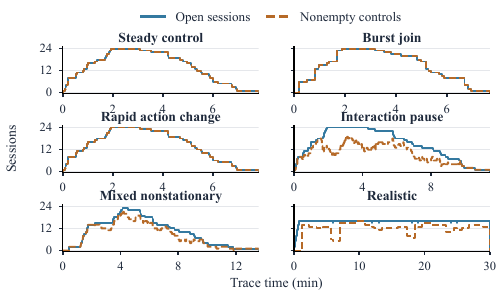}
  \caption{Open sessions (solid blue) and active-control sessions (dashed orange) across the six traces (24 identities each); gaps mark paused open sessions.}
  \label{fig:workload-timelines}
\end{figure}

\paragraph{Workloads.}
We replay six fixed ABot control traces. Each trace records
session arrivals, pauses, departures, and timestamped action updates. The
serving runtime applies latest-wins filtering when forming chunk jobs.
Single-node runs replay 24 session identities. Multi-node runs duplicate each
identity with identical timestamps for a total of 48. The first five workloads
each span 6,600 active session-seconds and exercise distinct patterns:
\texttt{steady\_control} keeps sessions continuously active,
\texttt{burst\_join} groups most arrivals into three synchronized waves,
\texttt{rapid\_action\_change} doubles the action-switch rate,
\texttt{interaction\_pause} inserts minute-long pauses into every session,
and \texttt{mixed\_nonstationary} varies arrivals, concurrency, and action
frequency together. \texttt{realistic} is a 30-minute trace with rolling
session replacements and long-tailed pauses. Component ablations use
\texttt{burst\_join}, and the slack-budget comparison uses
\texttt{mixed\_nonstationary}. Figure~\ref{fig:workload-timelines} plots open
and active session concurrency across the six traces.

\paragraph{Baselines and comparison scope.}
We compare TeleServe with FIFO and the streaming policies of
TurboServe~\cite{jiang2026turboserveservingstreamingvideo} and
SlackServe~\cite{xia2026adaptiveresourcemanagementquality} (GenServe~\cite{ye2026genserve}
is omitted as it targets independent requests without rolling KV state or
playout scheduling). All systems share matched traces, a 0.05\,s collection
window, and latest-wins action filtering; each baseline retains its native
scheduling and step/chunk preemption policy under coupled single-pool phase
execution, whereas TeleServe disaggregates phases. Per their native designs,
FIFO and TurboServe use fixed $(S,W){=}(4,18)$ ($Q{=}1.000$), whereas
quality-adaptive SlackServe and TeleServe share the same nine-$(S,W)$ pool and
reach closely matched mean quality ($Q\in[0.902,0.931]$ vs.\
$Q\in[0.895,0.904]$, within $0.005$ under burst and rapid-switch load;
Table~\ref{tab:main-eval}). Ablations compare runtime variants against the
default (\textbf{Ours}).

\subsection{Evaluation Metrics}
\label{sec:eval-metrics}

\paragraph{Latency.}
For each answered action change $i$, $a_i$ is its input time, $g_i$ is when
its responding chunk becomes RGB-ready, and $v_i$ is when that chunk's first
frame starts ordered 12~FPS playback (reconstructed logically without network
transport or browser rendering, starting once a chunk is RGB-ready and its
predecessor finishes). A2F-Gen is $g_i-a_i$, whereas A2F-Vis is $v_i-a_i$. TTFC
spans from a session's first effective non-empty input to its first RGB-ready
chunk. Percentiles cover answered actions after a 30\,s warmup and exclude
changes superseded by latest-wins filtering before dispatch. Quality-weighted
responsiveness, Q-A2F, also penalizes unanswered changes:
\[
  \mathrm{Q\mbox{-}A2F}=
  \frac{\sum_{i\in\mathcal{A}}q_i
  \exp\!\left(-(v_i-a_i)/\tau\right)}{|\mathcal{A}|+U},
  \qquad \tau=1\,\mathrm{s},
\]
where $\mathcal{A}$ is the set of answered changes, $U$ the unanswered count,
and $q_i$ the responding chunk's profiled quality.

\paragraph{Throughput and continuity.}
Producer FPS/session (denoted \textbf{FPS} in tables) divides generated frames
$F$ by total playable and stalled session-seconds,
$T_{\mathrm{play}}+T_{\mathrm{stall}}$, covering action and idle-continuation
chunks through final buffer drain. Profiled quality $Q=\sum_j f_jq_j/\sum_j f_j$
weights each completed chunk's offline-profiled quality $q_j$ (normalized to
the reference fidelity) by its frame count $f_j$. Quality-weighted continuity,
$\mathrm{Q\mbox{-}CPR}=Q\times T_{\mathrm{play}}/(T_{\mathrm{play}}+T_{\mathrm{stall}})$,
combines delivered visual quality with the fraction of session time covered by
playable video.
We profile $(S,W)\in\{2,3,4\}\times\{6,12,18\}$ offline on a fixed 108-frame
ABot rollout ($480\times 832$, BF16), combining action execution (50\%,
Qwen3-VL-Reranker-2B), temporal consistency (30\%, adjacent DINO ViT-B/16
cosine similarity~\cite{caron2021dino}), and visual fidelity (20\%,
SSIM~\cite{wang2004ssim} and CLIP ViT-L/14~\cite{radford2021clip} similarity
to the $S{=}4,W{=}18$ reference). Normalizing to the reference yields $q\in[0.888,1.000]$ (with stable
$Q_{\mathrm{act}}\in[0.365,0.415]$ and $Q_{\mathrm{temp}}\in[0.947,0.975]$
across all nine pairs), which each chunk inherits by its fidelity.
\subsection{End-to-End Results}
\label{sec:eval-e2e}

\begin{table*}[t]
  \caption{
  End-to-end results of four systems on six workloads with 24 sessions on four H100 GPUs. TTFC and A2F-Gen end at RGB readiness, and A2F-Vis ends when the responding chunk begins ordered 12~FPS playback.}
  \label{tab:main-eval}
  \centering
  \small
  \setlength{\tabcolsep}{4.5pt}
  \renewcommand{\arraystretch}{0.98}
  \begin{tabular}{@{}cl*{6}{R{1.05cm}}rrr@{}}
    \toprule
    \multicolumn{1}{c}{\multirow{2}{*}{\textbf{Workload}}} &
    \multicolumn{1}{c}{\multirow{2}{*}{\textbf{Method}}} &
    \multicolumn{2}{c}{\textbf{TTFC (s)}$\downarrow$} &
    \multicolumn{2}{c}{\textbf{A2F-Gen (s)}$\downarrow$} &
    \multicolumn{2}{c}{\textbf{A2F-Vis (s)}$\downarrow$} &
    \multicolumn{1}{c}{\multirow{2}{*}{\textbf{FPS}$\uparrow$}} &
    \multicolumn{1}{c}{\multirow{2}{*}{\textbf{Q-CPR}$\uparrow$}} &
    \multicolumn{1}{c}{\multirow{2}{*}{\textbf{Q-A2F}$\uparrow$}} \\
    \cmidrule(lr){3-4}\cmidrule(lr){5-6}\cmidrule(lr){7-8}
    & & \multicolumn{1}{c}{\textbf{p50}} & \multicolumn{1}{c}{\textbf{p95}} &
    \multicolumn{1}{c}{\textbf{p50}} & \multicolumn{1}{c}{\textbf{p95}} &
    \multicolumn{1}{c}{\textbf{p50}} & \multicolumn{1}{c}{\textbf{p95}} & & & \\
    \midrule
     & FIFO & 3.423 & 134.817 & 1.494 & 4.323 & 1.764 & 4.323 & 5.594 & 0.466 & 0.164 \\
     & TurboServe & 3.799 & 32.441 & 1.516 & 4.210 & 1.796 & 4.210 & 5.665 & 0.472 & 0.164 \\
     & SlackServe & \underline{2.730} & \underline{4.782} & \underline{1.232} & \underline{2.270} & \underline{1.561} & \underline{2.324} & \underline{10.038} & \underline{0.765} & \underline{0.198} \\
    \multirow{-4}{*}{\texttt{steady\_control}} & \textbf{TeleServe} & \textbf{0.252} & \textbf{0.653} & \textbf{0.450} & \textbf{1.128} & \textbf{0.984} & \textbf{1.657} & \textbf{11.850} & \textbf{0.888} & \textbf{0.354} \\
    \midrule
     & FIFO & \underline{3.753} & \underline{5.915} & 1.471 & 3.406 & 1.687 & 3.455 & 6.782 & 0.565 & 0.187 \\
     & TurboServe & 3.931 & 15.618 & 1.483 & 4.189 & 1.768 & 4.189 & 5.641 & 0.470 & 0.169 \\
     & SlackServe & 4.046 & 6.233 & \underline{1.065} & \underline{1.936} & \underline{1.492} & \underline{2.091} & \underline{11.033} & \underline{0.830} & \underline{0.208} \\
    \multirow{-4}{*}{\texttt{burst\_join}} & \textbf{TeleServe} & \textbf{0.326} & \textbf{1.308} & \textbf{0.472} & \textbf{1.176} & \textbf{0.969} & \textbf{1.641} & \textbf{11.858} & \textbf{0.886} & \textbf{0.359} \\
    \midrule
     & FIFO & 3.452 & 123.551 & 1.376 & 3.209 & 1.666 & 3.209 & 5.996 & 0.500 & 0.189 \\
     & TurboServe & 3.506 & 132.036 & 1.362 & 3.182 & 1.649 & 3.184 & 6.232 & 0.519 & 0.186 \\
     & SlackServe & \underline{3.377} & \underline{5.482} & \underline{0.972} & \underline{1.812} & \underline{1.372} & \underline{1.984} & \underline{11.104} & \underline{0.836} & \underline{0.229} \\
    \multirow{-4}{*}{\texttt{rapid\_action\_change}} & \textbf{TeleServe} & \textbf{0.243} & \textbf{0.646} & \textbf{0.529} & \textbf{1.154} & \textbf{0.995} & \textbf{1.648} & \textbf{11.914} & \textbf{0.895} & \textbf{0.342} \\
    \midrule
     & FIFO & 3.564 & 6.785 & 1.231 & 3.185 & 1.696 & 3.207 & 5.570 & 0.464 & 0.186 \\
     & TurboServe & 3.633 & 9.956 & 1.300 & 3.087 & 1.752 & 3.112 & 5.621 & 0.468 & 0.184 \\
     & SlackServe & \underline{3.328} & \underline{4.881} & \underline{0.902} & \underline{1.849} & \underline{1.462} & \underline{2.160} & \underline{7.540} & \underline{0.575} & \underline{0.222} \\
    \multirow{-4}{*}{\texttt{interaction\_pause}} & \textbf{TeleServe} & \textbf{0.256} & \textbf{0.734} & \textbf{0.443} & \textbf{1.140} & \textbf{0.999} & \textbf{1.677} & \textbf{11.836} & \textbf{0.885} & \textbf{0.350} \\
    \midrule
     & FIFO & \underline{3.306} & \underline{6.253} & 1.163 & 2.341 & 1.543 & 2.485 & 7.153 & 0.596 & 0.215 \\
     & TurboServe & 4.571 & 20.698 & 1.104 & 2.358 & 1.568 & 2.531 & 7.256 & 0.605 & 0.213 \\
     & SlackServe & 3.367 & 15.377 & \underline{0.743} & \underline{1.542} & \underline{1.381} & \underline{2.063} & \underline{9.334} & \underline{0.711} & \underline{0.238} \\
    \multirow{-4}{*}{\texttt{mixed\_nonstationary}} & \textbf{TeleServe} & \textbf{0.256} & \textbf{0.752} & \textbf{0.502} & \textbf{1.137} & \textbf{1.028} & \textbf{1.657} & \textbf{11.961} & \textbf{0.901} & \textbf{0.331} \\
    \midrule
     & FIFO & 1.611 & 7.829 & 0.760 & 1.379 & 6.413 & 130.935 & 8.565 & 0.714 & \underline{0.114} \\
     & TurboServe & \underline{1.174} & \underline{3.343} & 0.759 & 1.331 & \underline{5.740} & \underline{73.052} & 9.305 & 0.775 & 0.111 \\
     & SlackServe & \textbf{1.063} & 3.346 & \underline{0.617} & \underline{1.123} & 61.177 & 276.352 & \underline{11.139} & \underline{0.864} & 0.009 \\
    \multirow{-4}{*}{\texttt{realistic}} & \textbf{TeleServe} & 1.303 & \textbf{2.641} & \textbf{0.458} & \textbf{1.053} & \textbf{1.051} & \textbf{1.648} & \textbf{11.977} & \textbf{0.893} & \textbf{0.329} \\
    \bottomrule
  \end{tabular}
\end{table*}

\paragraph{Latency.}
TeleServe achieves the lowest p95 A2F-Gen and A2F-Vis on every workload
(Table~\ref{tab:main-eval}), bounding tail visible
latency to 1.64--1.68\,s and median latency to 0.44--0.53\,s (A2F-Gen) and
0.97--1.05\,s (A2F-Vis), versus 0.62--1.52\,s and 1.37--61.2\,s for baselines.
Even on the first five workloads where baseline buffers stay shallow,
TeleServe cuts buffer-independent p95 A2F-Gen by 1.36--2.01$\times$
(1.13--1.18\,s vs.\ 1.54--2.27\,s for SlackServe), p95 TTFC by
3.7--20.4$\times$, and p95 A2F-Vis by 1.20--1.40$\times$. On
\texttt{realistic}, FIFO, TurboServe, and SlackServe suffer backlog tails of
130.9\,s, 73.1\,s, and 276.4\,s (54.9--246.1$\times$ their p95 A2F-Gen), with
SlackServe worst (276.4\,s, 0.009 Q-A2F vs.\
0.329) as faster production builds deeper stale buffers during pauses; across
the trace's 32,721 inputs, TeleServe also answers more actions (21,110,
64.5\%) than SlackServe (19,569, 59.8\%), TurboServe (16,635, 50.8\%), and FIFO
(15,429, 47.2\%), with shorter p95 TTFC (2.64 vs.\ 3.35\,s).

\paragraph{Throughput and continuity.}
TeleServe eliminates visible-response tails without sacrificing continuity or
quality: it sustains 11.84--11.98 FPS/session across all six workloads,
matching the 12~FPS playback rate and delivering
1.07--1.57$\times$ the throughput of the strongest baseline per workload. It
leads on both quality-weighted metrics across every trace, reaching
0.885--0.901 Q-CPR and 0.329--0.359 Q-A2F versus 0.575--0.864 Q-CPR and
0.114--0.238 Q-A2F for the best baseline. The largest gain occurs on
\texttt{interaction\_pause} (11.84 vs.\ 7.54 FPS/session, 1.57$\times$), as
baselines struggle across minute-long pauses and resumes.
\subsection{Slack Budget and Bounded Dispatch}
\label{sec:eval:slack-ceiling}

\begin{table}[t]
  \caption{
  Paired slack budgets on \texttt{mixed\_nonstationary}. $\tau_{\mathrm{nom}}$ bounds ordinary jobs and $\tau_{\mathrm{act}}$ bounds jobs answering changed actions, both in seconds; the starred row is Ours.}
  \label{tab:slack-ablation}
  \centering
  \footnotesize
  \setlength{\tabcolsep}{1.5pt}
  \renewcommand{\arraystretch}{0.98}
  \begin{tabular*}{\columnwidth}{@{\extracolsep{\fill}}rrrrrrr@{}}
    \toprule
    \multicolumn{1}{c}{$\boldsymbol{\tau}_{\mathrm{nom}}$} & \multicolumn{1}{c}{$\boldsymbol{\tau}_{\mathrm{act}}$} &
    \multicolumn{1}{c}{\textbf{FPS}$\uparrow$} &
    \multicolumn{1}{c}{\textbf{Q-CPR}$\uparrow$} & \multicolumn{1}{c}{\textbf{Q-A2F}$\uparrow$} &
    \multicolumn{1}{c}{\textbf{TTFC}$\downarrow$} & \multicolumn{1}{c}{\textbf{A2F-Vis}$\downarrow$} \\
    \midrule
    0.300\rlap{$^{\star}$} & 0.800 & \underline{11.961} & \underline{0.901} & \textbf{0.331} & 0.752 & \underline{1.657} \\
    0.100 & 0.300 & 11.239 & 0.838 & \underline{0.315} & 0.779 & \textbf{1.227} \\
    0.600 & 1.200 & 11.352 & 0.857 & 0.298 & \underline{0.729} & 1.926 \\
    1.000 & 1.500 & 11.248 & 0.850 & 0.285 & 0.739 & 2.218 \\
    \multicolumn{2}{@{}l}{Unbounded} & \textbf{11.979} & \textbf{0.959} & 0.093 & \textbf{0.554} & 111.466 \\
    \bottomrule
  \end{tabular*}
\end{table}

\begin{figure}[t]
  \centering
  \includegraphics[width=\columnwidth]{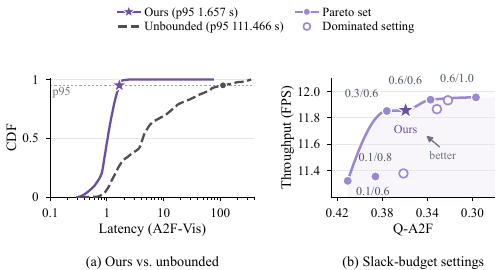}
  \caption{
  Slack-budget comparisons. (a) A2F-Vis CDFs with and without a slack budget on \texttt{mixed\_nonstationary} (log latency axis). (b) Q-A2F and FPS/session for nine threshold pairs on \texttt{burst\_join}; filled markers show non-dominated pairs and the curve guides the eye.}
  \label{fig:slack-ceiling}
\end{figure}

Bounding playout lookahead eliminates the visible-response tail without hurting
throughput. On \texttt{mixed\_nonstationary} (Table~\ref{tab:slack-ablation},
Figure~\ref{fig:slack-ceiling}(a)), Ours and Unbounded reach 11.96 and 11.98
FPS/session. Because unbounded lookahead provides ample slack, it runs mostly
at high fidelity ($Q\approx 0.960$, 0.959 Q-CPR, 0.55\,s p95 TTFC) while still
sustaining 11.98 FPS/session---far above fixed-fidelity FIFO (7.15) and
TurboServe (7.26)---confirming that high throughput stems from phase execution
and BubbleBatch rather than fidelity reduction; removing the slack budget
inflates p95 A2F-Vis by 67$\times$ (1.66 to 111.5\,s), collapsing Q-A2F to
0.093.

Choosing the nominal and post-action slack-budget pair ($\tau_{\mathrm{nom}}$
for ordinary continuation jobs and $\tau_{\mathrm{act}}$ for changed-action
jobs, while response-critical jobs bypass the hold;
\S\ref{sec:design-concepts}) directly trades buffer protection against response
freshness. Tightening the pair to 0.10/0.30\,s trims p95 A2F-Vis to 1.23\,s at
the cost of buffer starvation during arrival bursts (11.24 FPS/session, 0.838
Q-CPR). Conversely, relaxing it to 0.60/1.20\,s or 1.00/1.50\,s degrades both
responsiveness and continuity: p95 A2F-Vis rises to 1.93\,s and 2.22\,s while
throughput drops to 11.35 and 11.25 FPS/session (Q-CPR 0.857 and 0.850),
because overly generous budgets let steady sessions over-admit continuation
chunks during load spikes and crowd out burst arrivals. The 0.30/0.80\,s
default balances both goals, sustaining 11.96 FPS/session and 0.901 Q-CPR at
1.66\,s p95 A2F-Vis with peak Q-A2F (0.331).

This balance generalizes across workloads: sweeping nine threshold pairs on
\texttt{burst\_join} (Figure~\ref{fig:slack-ceiling}(b)) places the
0.30/0.80\,s default at the knee of the non-dominated Q-A2F--FPS frontier,
where tighter $\tau_{\mathrm{nom}}$ limits stale buffering while wider
$\tau_{\mathrm{act}}$ gives changed-action bursts enough headroom to avoid
stalls. Although 0.60/0.60\,s slightly raises FPS (11.94 vs.\ 11.86) and trims
p95 A2F-Vis (1.57 vs.\ 1.64\,s), Ours achieves higher Q-A2F (0.359 vs.\ 0.337);
conversely, sweeping SlackServe's own deadline budget across $0.41$--$3.28$\,s
cannot close either gap (Table~\ref{tab:slackserve-ddl},
\S\ref{sec:discussion-theory}).

\subsection{Interactive Disaggregation}
\label{sec:eval:disaggregation}

\begin{table}[t]
  \caption{
  Interactive Disaggregation on \texttt{burst\_join} (latency/Q-A2F ranked at $\ge$11~FPS). (a) Design alternatives; (b) denoise:refresh partitions (Ours is 3:1).}
  \label{tab:disaggregation-ablation}
  \centering
  \footnotesize
  \setlength{\tabcolsep}{1.5pt}
  \renewcommand{\arraystretch}{0.98}
  \begin{tabular*}{\columnwidth}{@{\extracolsep{\fill}}lrrrrr@{}}
    \toprule
    \textbf{Configuration} & \multicolumn{1}{c}{\textbf{FPS}$\uparrow$} &
    \multicolumn{1}{c}{\textbf{Q-CPR}$\uparrow$} & \multicolumn{1}{c}{\textbf{Q-A2F}$\uparrow$} &
    \multicolumn{1}{c}{\textbf{TTFC}$\downarrow$} & \multicolumn{1}{c}{\textbf{A2F-Vis}$\downarrow$} \\
    \midrule
    \multicolumn{6}{@{}l}{\textit{(a) Design choices}} \\
    \textbf{Ours} & \textbf{11.858} & \underline{0.886} & \textbf{0.359} & \textbf{1.308} & \textbf{1.641} \\
    Disabled & 7.127 & 0.532 & 0.270 & 1.837 & 2.083 \\
    Coupled RGB/KV & 11.558 & 0.863 & 0.338 & 1.539 & 1.688 \\
    Sync VAE & \underline{11.853} & \textbf{0.887} & \underline{0.351} & \underline{1.375} & \underline{1.647} \\
    Serialized handoff & 10.630 & 0.795 & 0.360 & 1.314 & 1.650 \\
    \midrule
    \multicolumn{6}{@{}l}{\textit{(b) Worker partition}} \\
    \textbf{Ours (3:1)} & \textbf{11.858} & \textbf{0.886} & \textbf{0.359} & \underline{1.308} & \textbf{1.641} \\
    Shared D/R pool & \underline{11.824} & \underline{0.884} & \underline{0.344} & \textbf{1.290} & \underline{1.696} \\
    2:2 partition & 9.555 & 0.715 & 0.389 & 1.343 & 1.597 \\
    1:3 partition & 6.650 & 0.496 & 0.379 & 1.596 & 1.559 \\
    \bottomrule
  \end{tabular*}
\end{table}

Logical completion decoupling and asynchronous handoff are the largest single
drivers of continuity and responsiveness on \texttt{burst\_join}
(Table~\ref{tab:disaggregation-ablation}(a)). Fully disabling Interactive
Disaggregation (reverting to monolithic per-chunk execution where denoising,
cache writing, and decoding run serially without cross-phase pipelining or
refresh batching) collapses throughput from 11.86 to 7.13 FPS/session (0.532
Q-CPR) and inflates p95 TTFC (1.84 vs.\ 1.31\,s) and A2F-Vis (2.08 vs.\
1.64\,s). Isolating sub-mechanisms confirms their roles: re-coupling RGB and KV
completion drops throughput to 11.56 FPS/session (0.863 Q-CPR, 0.338 Q-A2F) and
pushes p95 TTFC to 1.54\,s and A2F-Vis to 1.69\,s (matching
\S\ref{sec:motivation-completion}, where RGB finishes ahead of cache commit in
96.6\% of jobs with a 105.6\,ms mean gap), while synchronous VAE decoding
raises p95 TTFC to 1.38\,s at 11.85 FPS/session.

Asynchronous state handoff is equally vital for sustaining throughput under
disaggregation: serializing handoff turns inter-stage NCCL transfers into
synchronous stalls on the critical path, cutting throughput to 10.63
FPS/session (0.795 Q-CPR) and raising p95 A2F-Gen from 1.18\,s to 1.51\,s
(while Q-A2F remains 0.360 vs.\ 0.359). Overlapping boundary transfers with
independent ready compute eliminates these stalls while preserving causal
dependencies.

Interactive Disaggregation supports both shared-pool and split-pool deployments
once compute demand is matched (Table~\ref{tab:disaggregation-ablation}(b)). A
zero-copy shared denoise/refresh pool already captures 99.7\% of split-pool
throughput (11.82 vs.\ 11.86 FPS/session, 0.884 Q-CPR) with 1.29\,s p95 TTFC,
making it attractive under tight memory or interconnect budgets, while the 3:1
split pool isolates cross-phase interference on response-critical jobs to trim
the last 55\,ms of p95 A2F-Vis (1.64 vs.\ 1.70\,s) and lift Q-A2F from 0.344 to
0.359. Because four-step denoising dominates single-pass cache writing in ABot,
over-allocating refresh workers (2:2 and 1:3) starves denoising (9.56 and 6.65
FPS/session), whose shorter p95 A2F-Vis reflects depleted buffers rather than
faster serving.

\subsection{StepSlice: Step-Boundary Scheduling}
\label{sec:eval:stepslice}

\begin{table}[t]
  \caption{
  StepSlice on \texttt{burst\_join}: Ours versus disabled, static-affinity, chunk-locked, and unranked variants (latency/Q-A2F ranked at $\ge$11~FPS).}
  \label{tab:stepslice-ablation}
  \centering
  \footnotesize
  \setlength{\tabcolsep}{1.5pt}
  \renewcommand{\arraystretch}{0.98}
  \begin{tabular*}{\columnwidth}{@{\extracolsep{\fill}}lrrrrr@{}}
    \toprule
    \textbf{Configuration} & \multicolumn{1}{c}{\textbf{FPS}$\uparrow$} &
    \multicolumn{1}{c}{\textbf{Q-CPR}$\uparrow$} & \multicolumn{1}{c}{\textbf{Q-A2F}$\uparrow$} &
    \multicolumn{1}{c}{\textbf{TTFC}$\downarrow$} & \multicolumn{1}{c}{\textbf{A2F-Vis}$\downarrow$} \\
    \midrule
    \textbf{Ours} & \textbf{11.858} & \textbf{0.886} & 0.359 & \underline{1.308} & \underline{1.641} \\
    Disabled & 10.293 & 0.790 & 0.344 & 1.125 & 1.648 \\
    Static affinity & 11.528 & 0.862 & \underline{0.366} & \textbf{1.088} & \textbf{1.626} \\
    Chunk-locked & \underline{11.774} & \underline{0.881} & \textbf{0.369} & 1.360 & 1.642 \\
    No joint ranking & 10.276 & 0.788 & 0.337 & 1.224 & 1.662 \\
    \bottomrule
  \end{tabular*}
\end{table}

StepSlice operates as a two-tier scheduler where global cost-aware placement
and worker-local urgency ranking provide the primary continuity gain under
bursty load (Table~\ref{tab:stepslice-ablation}). On \texttt{burst\_join},
disabling StepSlice or removing joint ranking causes nearly identical
degradations: throughput drops from 11.86 to 10.29 and 10.28 FPS/session (Q-CPR
0.790 and 0.788 vs.\ 0.886) and Q-A2F falls from 0.359 to 0.344 and 0.337.
Without cost-aware placement, early arrivals claim idle GPUs (1.13 and 1.22\,s
p95 TTFC vs.\ 1.31\,s), but subsequent hotspots starve active sessions.

Dynamic placement outperforms static pinning during synchronized arrival waves
by trading modest migration cost for balanced queues
(\S\ref{sec:stepslice-placement}). Pinning sessions to their initial workers
avoids migration (1.09\,s p95 TTFC, 1.63\,s p95 A2F-Vis), yet concentrates
six-session join waves on fewer GPUs, lowering throughput to 11.53 vs.\ 11.86
FPS/session (0.862 vs.\ 0.886 Q-CPR).

On top of global placement, local step-boundary reselection trims startup and
generation tails under worker contention. Locking workers to finish an admitted
chunk (Chunk-locked) delays arriving urgent jobs by up to three DiT steps,
lowering FPS (11.77 vs.\ 11.86) and raising p95 TTFC (1.36 vs.\ 1.31\,s) and
A2F-Gen (1.21 vs.\ 1.18\,s; shallower buffers explain its 1.642\,s A2F-Vis).

\subsection{BubbleBatch: Phase-Specific Batching}
\label{sec:eval:bubblebatch}

\begin{table}[t]
  \caption{
  BubbleBatch on \texttt{burst\_join}: Ours vs.\ ablated variants (latency/Q-A2F at $\ge$11~FPS).}
  \label{tab:bubblebatch-ablation}
  \centering
  \footnotesize
  \setlength{\tabcolsep}{1.5pt}
  \renewcommand{\arraystretch}{0.98}
  \begin{tabular*}{\columnwidth}{@{\extracolsep{\fill}}lrrrrr@{}}
    \toprule
    \textbf{Configuration} & \multicolumn{1}{c}{\textbf{FPS}$\uparrow$} &
    \multicolumn{1}{c}{\textbf{Q-CPR}$\uparrow$} & \multicolumn{1}{c}{\textbf{Q-A2F}$\uparrow$} &
    \multicolumn{1}{c}{\textbf{TTFC}$\downarrow$} & \multicolumn{1}{c}{\textbf{A2F-Vis}$\downarrow$} \\
    \midrule
    \textbf{Ours} & \textbf{11.858} & \textbf{0.886} & \textbf{0.359} & \textbf{1.308} & \textbf{1.641} \\
    Disabled & 8.926 & 0.666 & 0.422 & 1.472 & 1.520 \\
    Single pipeline & 10.410 & 0.777 & 0.397 & 1.740 & 1.627 \\
    Serialized prep & \underline{10.543} & \underline{0.787} & 0.410 & 1.137 & 1.510 \\
    \bottomrule
  \end{tabular*}
\end{table}

BubbleBatch's dual-pipeline overlap and cross-session cache-writing batching
are essential for sustaining near-continuous playback
(Table~\ref{tab:bubblebatch-ablation}). Disabling BubbleBatch on
\texttt{burst\_join} (one active denoise job, no overlap, singleton refresh)
drops throughput from 11.86 to 8.93 FPS/session (0.666 vs.\ 0.886 Q-CPR).
Removing only the denoise preparation pipeline (single pipeline) or serializing
preparation still lowers throughput to 10.41 and 10.54 FPS/session (0.777 and
0.787 Q-CPR) while inflating p95 TTFC to 1.74\,s and p95 A2F-Gen from 1.18\,s
to 1.37\,s, respectively. Denoise-side preparation overlap therefore recovers
roughly half of BubbleBatch's total throughput gain, while cross-session
cache-writing batching and multi-job residency supply the remainder.

The apparently lower p95 A2F-Vis (1.52\,s and 1.51\,s vs.\ 1.64\,s) and higher
Q-A2F (0.422 and 0.410 vs.\ 0.359) of the Disabled and Serialized prep variants
are an artifact of buffer starvation rather than faster serving: lower
throughput drains playback buffers so new chunks wait behind fewer queued
frames, but sessions stall far more often (8.93 and 10.54 FPS/session).

\begin{figure}[t]
  \centering
  \includegraphics[width=\columnwidth]{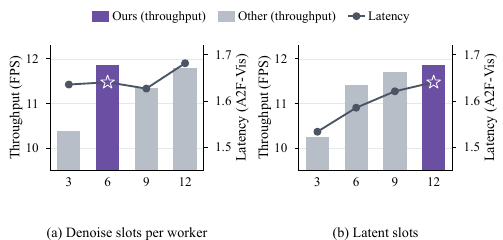}
  \caption{
  Capacity settings on \texttt{burst\_join}: (a) denoise slots/worker; (b) latent slots. Bars show FPS/session and lines show p95 A2F-Vis (purple is Ours).}
  \label{fig:eval-capacity}
\end{figure}

\paragraph{Capacity settings.}
Figure~\ref{fig:eval-capacity} sweeps denoise and latent slot capacities
independently on \texttt{burst\_join}. Six denoise slots per worker achieve the
highest throughput (11.86 vs.\ 11.35 FPS/session at nine slots), while p95
A2F-Vis stays within 1.63--1.68\,s across all four settings
(Figure~\ref{fig:eval-capacity}(a)); admitting beyond six concurrent jobs adds
resident KV pressure and forces tighter fidelity/placement trade-offs without
increasing GPU compute. Conversely, increasing latent slots from 3 to 12
expands the resident pipeline buffer and creates more cross-session
cache-writing batch opportunities, raising throughput from 10.25 to 11.86
FPS/session with only a modest rise in p95 A2F-Vis from 1.53\,s to 1.64\,s
(Figure~\ref{fig:eval-capacity}(b)).

\subsection{Multi-Node Evaluation}
\label{sec:eval:multi-node}

Scaling to two four-GPU NVIDIA H100 nodes serving 48 session identities widens
TeleServe's advantage over all baselines (Table~\ref{tab:multi-node-eval}).
Each node retains the 3:1 denoise:refresh partition under a single session
coordinator. Across all six workloads, TeleServe delivers the highest
throughput (11.46--11.96 vs.\ 5.17--10.02 FPS/session) and the lowest p95
TTFC, A2F-Gen, and A2F-Vis. It holds p95 A2F-Vis to 1.63--1.68\,s, reducing
visible tail latency by 4.30--27.52$\times$ on the first five workloads and by
68.5$\times$ on \texttt{realistic} relative to the lowest-latency baseline. On \texttt{mixed\_nonstationary} and \texttt{realistic}, all three baselines
see p95 A2F-Vis explode to 46.2--174.4\,s despite 1.26--1.81\,s p95 A2F-Gen due
to unbounded lookahead backlog. More broadly, coupled single-pool baselines
scale poorly across a unified two-node cluster serving a shared 48-session
arrival stream (rather than two isolated 4-GPU partitions), even though average
per-GPU session density matches the single-node setup: synchronized join waves
double to 12 concurrent arrivals, and without slack-bounded admission or
asynchronous cross-node phase balancing, cross-node state-transfer stalls and
load skew amplify sharply. Sessions on less contended workers surge ahead and
accumulate deep stale playback buffers (pushing baseline p95 A2F-Vis to
17.4--53.0\,s even on \texttt{steady\_control}--\texttt{interaction\_pause},
compared with 2.0--4.3\,s on a single node), while competing sessions starve on
congested workers, depressing average throughput to 5.17--10.02 FPS/session and
inflating p95 TTFC up to 30.6\,s. The degradation is especially acute for
SlackServe under non-stationary load: on \texttt{mixed\_nonstationary} and
\texttt{interaction\_pause}, SlackServe falls to 5.82 and 7.28 FPS/session with
46.2\,s and 53.0\,s p95 A2F-Vis (and 30.6\,s p95 TTFC on
\texttt{interaction\_pause}), whereas TeleServe sustains 11.93 and 11.70
FPS/session with 1.68\,s and 1.66\,s p95 A2F-Vis and under 0.70\,s p95 TTFC.
\begin{table}[t]
  \caption{
  Multi-node results on six workloads (48 sessions, two 4-GPU H100 nodes; latency at $\ge$11~FPS).}
  \label{tab:multi-node-eval}
  \centering
  \footnotesize
  \setlength{\tabcolsep}{0.4pt}
  \renewcommand{\arraystretch}{0.98}
  \begin{tabular*}{\columnwidth}{@{\extracolsep{\fill}}clrrrr@{}}
    \toprule
    \textbf{Workload} & \textbf{Method} &
    \multicolumn{1}{c}{\textbf{FPS}$\uparrow$} &
    \multicolumn{1}{c}{\textbf{TTFC}$\downarrow$} &
    \multicolumn{1}{c}{\textbf{A2F-Gen}$\downarrow$} &
    \multicolumn{1}{c}{\textbf{A2F-Vis}$\downarrow$} \\
    \midrule
     & FIFO & 5.629 & 14.749 & 3.820 & 24.261 \\
     & TurboServe & 5.591 & 14.585 & 3.707 & 24.862 \\
     & SlackServe & \underline{7.954} & 7.101 & 2.030 & 7.143 \\
    \multirow{-4}{*}{\texttt{steady\_control}} & \textbf{TeleServe} & \textbf{11.737} & \textbf{0.803} & \textbf{1.195} & \textbf{1.662} \\
    \midrule
     & FIFO & 5.391 & 23.007 & 3.989 & 17.358 \\
     & TurboServe & 5.331 & 18.794 & 3.827 & 21.117 \\
     & SlackServe & \underline{9.209} & 9.116 & 1.788 & 29.070 \\
    \multirow{-4}{*}{\texttt{burst\_join}} & \textbf{TeleServe} & \textbf{11.462} & \textbf{1.902} & \textbf{1.263} & \textbf{1.643} \\
    \midrule
     & FIFO & 5.416 & 15.444 & 3.046 & 27.604 \\
     & TurboServe & 5.452 & 14.062 & 3.072 & 40.163 \\
     & SlackServe & \underline{8.015} & 6.518 & 1.621 & 44.605 \\
    \multirow{-4}{*}{\texttt{rapid\_action\_change}} & \textbf{TeleServe} & \textbf{11.807} & \textbf{0.699} & \textbf{1.201} & \textbf{1.647} \\
    \midrule
     & FIFO & 5.785 & 9.256 & 2.777 & 22.463 \\
     & TurboServe & 5.170 & 4.905 & 3.231 & 27.918 \\
     & SlackServe & \underline{7.275} & 30.639 & 1.452 & 53.015 \\
    \multirow{-4}{*}{\texttt{interaction\_pause}} & \textbf{TeleServe} & \textbf{11.697} & \textbf{0.668} & \textbf{1.198} & \textbf{1.662} \\
    \midrule
     & FIFO & \underline{7.708} & 6.463 & 1.743 & 88.029 \\
     & TurboServe & 7.408 & 12.921 & 1.811 & 93.876 \\
     & SlackServe & 5.815 & 14.406 & 1.440 & 46.237 \\
    \multirow{-4}{*}{\texttt{mixed\_nonstationary}} & \textbf{TeleServe} & \textbf{11.930} & \textbf{0.580} & \textbf{1.168} & \textbf{1.680} \\
    \midrule
     & FIFO & 7.796 & 5.694 & 1.728 & 111.486 \\
     & TurboServe & 7.659 & 11.064 & 1.788 & 174.373 \\
     & SlackServe & \underline{10.020} & 4.851 & 1.256 & 146.596 \\
    \multirow{-4}{*}{\texttt{realistic}} & \textbf{TeleServe} & \textbf{11.955} & \textbf{1.345} & \textbf{1.080} & \textbf{1.628} \\
    \bottomrule
  \end{tabular*}
\end{table}

TeleServe actively places phases and migrates state across both nodes rather
than pinning sessions to a single node. Across 125,544 chunk jobs, 34.4\% run
denoising and cache writing on different nodes, and 16.6\% incur at least one
cross-node state migration (20,803 migrations totaling 21.4\,TiB across all 48
sessions). Regular handoffs transfer a 438.8\,KiB final latent and return a
411.3\,MiB KV increment (\S\ref{sec:disagg-handoff}), whereas StepSlice
migrations move retained KV history with a median payload of 1,006.8\,MiB
(\S\ref{sec:stepslice-placement}).

Doubling both sessions and GPUs preserves single-node responsiveness:
multi-node p95 A2F-Vis stays within 0.02\,s of Table~\ref{tab:main-eval}.
\texttt{burst\_join} sees the largest throughput shift (11.86 to 11.46
FPS/session) as synchronized waves double from 6 to 12 joins. Although
cross-node state readiness takes longer (p50/p95 of 98.3/160.2\,ms vs.\
46.6/95.9\,ms intra-node) and migrated jobs see slightly higher p95
dispatch-to-RGB latency (833.9--1,235.9\,ms vs.\ 720.2--1,121.8\,ms),
asynchronous transfers on dedicated streams (\S\ref{sec:disagg-handoff},
\S\ref{sec:bubblebatch-denoise}) let workers advance other ready sessions while
a relocated phase waits.

%% file: sections/06-discussion.tex
\input{figures/experiment_reconciled_20261117/data/profile_rank_agreement}

\section{Discussion}
\label{sec:discussion}

\begin{figure}[t]
  \centering
  \includegraphics[width=\columnwidth]{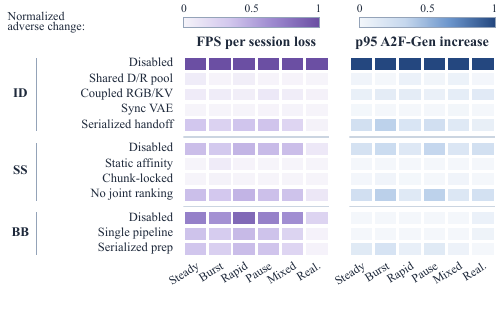}
  \caption{Component ablations across six workloads for Interactive
  Disaggregation (ID), StepSlice (SS), and BubbleBatch (BB), normalized by each
  workload's max delta; darker cells mark larger FPS loss or latency rise.}
  \label{fig:discussion-profile}
\end{figure}

\paragraph{Consistency across workloads.}
\label{sec:discussion-workloads}
Evaluating the 12 component ablation variants plotted in
Figure~\ref{fig:discussion-profile}
(from Tables~\ref{tab:disaggregation-ablation}--\ref{tab:bubblebatch-ablation},
excluding the 2:2 and 1:3 partition sweeps)
across all six single-node workloads
yields strong pairwise rank agreement under Kendall's $\tau_b$ across all 15
workload pairs: median $\tau_b$ is \ProfileTauFpsMedian{} for per-session FPS
(range \ProfileTauFpsMin{}--\ProfileTauFpsMax{}) and \ProfileTauGenMedian{} for
p95 A2F-Gen (range \ProfileTauGenMin{}--\ProfileTauGenMax{}). Across every
workload, disabling Interactive Disaggregation causes the largest throughput
loss and latency increase (so dominant on the 30-minute \texttt{realistic}
trace that normalizing by it makes other deltas appear lighter in that column),
while StepSlice and BubbleBatch vary more with arrival bursts and pauses.

\paragraph{Robustness across other WAMs.}
\label{sec:discussion-generality}
TeleServe's abstractions generalize to other interactive world action models
(WAMs) combining iterative denoising, stateful decoding, and rolling KV caches.
On Matrix-Game~2.0~\cite{he2025matrixgame2} (1.8B, $352\times640$, BF16 DiT,
FP16 VAE on one H100 across three 20-chunk seeds after five warmup chunks),
CUDA events over 45 chunks measure p50/p95 latencies of 259.7/281.6\,ms for
three denoising steps, 84.9/92.7\,ms for cache writing (17.4\% median share),
and 144.0/144.2\,ms for VAE decoding. Decoding ahead of cache writing yields
bitwise-identical outputs across all 60 chunks, confirming Interactive
Disaggregation applies directly while StepSlice and BubbleBatch isolate
per-session video, keyboard, and mouse caches. LongLive~\cite{yang2026longlive}
and MotionStream~\cite{shin2026motionstream} similarly map onto priced
prompt-switch cache recomputation and rolling attention-sink caches.

\begin{table}[t]
  \caption{
  SlackServe initial deadline sweep ($1\times$--$8\times$ the $0.41$\,s chunk time; 24 runs across six workloads) vs.\ \textbf{Ours}: six-workload means, splitting p95 A2F-Vis into five traces (\textbf{Vis-5}) and \texttt{realistic} (\textbf{Real.}).}
  \label{tab:slackserve-ddl}
  \centering
  \footnotesize
  \setlength{\tabcolsep}{1.5pt}
  \renewcommand{\arraystretch}{0.98}
  \begin{tabular*}{\columnwidth}{@{\extracolsep{\fill}}lrrrrr@{}}
    \toprule
    \textbf{Setting (budget)} & \multicolumn{1}{c}{\textbf{FPS}$\uparrow$} &
    \multicolumn{1}{c}{\textbf{TTFC}$\downarrow$} &
    \multicolumn{1}{c}{\textbf{Q-A2F}$\uparrow$} &
    \multicolumn{1}{c}{\textbf{Vis-5}$\downarrow$} &
    \multicolumn{1}{c}{\textbf{Real.}$\downarrow$} \\
    \midrule
    SlackServe $1\times$ (0.41\,s) & 10.182 & 4.096 & 0.198 & 2.094 & 283.734 \\
    SlackServe $2\times$ (0.82\,s) & 10.198 & \underline{3.977} & 0.199 & 2.075 & 287.992 \\
    SlackServe $4\times$ (1.64\,s) & 10.520 & 4.246 & \underline{0.205} & 2.045 & 289.026 \\
    SlackServe $8\times$ (3.28\,s) & \underline{10.554} & 4.926 & 0.202 & \underline{2.035} & \underline{256.149} \\
    \textbf{Ours (0.30/0.80\,s)} & \textbf{11.899} & \textbf{1.122} & \textbf{0.344} & \textbf{1.656} & \textbf{1.648} \\
    \bottomrule
  \end{tabular*}
\end{table}

\paragraph{Why deadline-only control falls short.}
\label{sec:discussion-theory}
Table~\ref{tab:slackserve-ddl} sweeps SlackServe's initial deadline budget over
$1\times$--$8\times$ the $0.41$\,s reference chunk duration across all six
workloads (24 runs, including a matched $4\times$ rerun; $Q\in[0.905,0.932]$).
No deadline setting approaches TeleServe: \texttt{realistic} p95 A2F-Vis stays
at $256.1$--$289.0$\,s (0.009--0.019 Q-A2F), \texttt{interaction\_pause} and
\texttt{mixed\_nonstationary} stay capped at $7.84$--$7.88$ and $9.44$--$9.85$
FPS/session across all budgets, and tightening deadlines from $4\times$ to
$1\times$ actually hurts both FPS ($11.58/11.70 \to 10.29/10.33$) and p95
A2F-Vis ($2.03/1.96 \to 2.18/2.09$\,s) on \texttt{steady\_control} and
\texttt{rapid\_action\_change}. Three structural gaps explain why deadline
control alone---even with a slack cap---cannot match TeleServe: (1)
\emph{coupled critical-path inflation} delays RGB release to
$T^{\mathrm{den}}{+}T^{\mathrm{ref}}{+}T^{\mathrm{vae}}$
(Eq.~\ref{eq:disagg-events}), so capping $\hat{L}_u \le \tau_{\mathrm{nom}}$
either violates $T_{\mathrm{rgb}} \le \tau_{\mathrm{nom}}$ under bursts
(turning backlog into stalls) or forces larger $\tau_{\mathrm{nom}}$ that
re-inflates A2F-Vis; (2) \emph{action-blind priority inversion} ranks admitted
jobs solely by $\hat{L}_u$, favoring an idle continuation with smaller buffer
($\hat{L}_{u_1}{<}\hat{L}_{u_2}$) over a waiting action with
$D(j){=}\min(\hat{L}_{u_2},\tau_{\mathrm{act}}{-}a_{u_2}){<}\hat{L}_{u_1}$; and
(3) \emph{burst service-rate deficit} leaves preparation bubbles
($T^{\mathrm{prep}}$) exposed and prevents cross-session cache-writing batching
independent of multi-step denoising.

\paragraph{Limitations and future work.}
\label{sec:discussion-limitations}
TeleServe currently uses static thresholds ($(\tau_{\mathrm{nom}},
\tau_{\mathrm{act}})$, pool split, and slot limits) and binds continuation
fidelity budgets directly to $\hat{L}_u(t_{\mathrm{adm}})\le\tau_{\mathrm{nom}}$,
favoring conservative $(S,W)$ choices even under light load. Future work
includes decoupling admission caps from fidelity budgets when queues are idle,
closed-loop threshold adaptation from live telemetry, and sharded coordinators.

%% file: figures/experiment_reconciled_20261117/data/profile_rank_agreement.tex
\newcommand{\ProfileTauFpsMedian}{0.818}
\newcommand{\ProfileTauFpsMin}{0.636}
\newcommand{\ProfileTauFpsMax}{0.970}
\newcommand{\ProfileTauGenMedian}{0.848}
\newcommand{\ProfileTauGenMin}{0.485}
\newcommand{\ProfileTauGenMax}{0.970}

%% file: sections/05-related-work.tex
\section{Related Work}
\label{sec:related}

\paragraph{Interactive world models and streaming generation.}
iVideoGPT, retrieval-augmented world models, ABot-World-0, and LingBot-World
enable action-conditioned
rollouts~\cite{wu2024ivideogpt,chen2025interactiveworldmodels,jiang2026abotworld,lingbotworld2026};
LongLive, MotionStream, and StreamDiffusionV2 target real-time streaming
video~\cite{yang2026longlive,shin2026motionstream,feng2026streamdiffusionv2}.
TeleServe solves the complementary multi-session GPU serving problem:
continuous playback with prompt action response.

\paragraph{Diffusion and LLM serving.}
GenServe co-serves diffusion with step preemption, dynamic batching, and elastic
parallelism~\cite{ye2026genserve}; Orca schedules at iteration boundaries and
vLLM pages KV memory~\cite{yu2022orca,kwon2023vllm}; Splitwise and DistServe
disaggregate prefill/decode, Mooncake pools KV cache, and Llumnix migrates
stateful requests~\cite{patel2024splitwise,zhong2024distserve,qin2025mooncake,sun2024llumnix},
reflecting computation--bandwidth--memory trade-offs in AI
infrastructure~\cite{AITrinity26}. Action-conditioned video also couples
placement and step scheduling to playout slack, action age, and state commits.

\paragraph{Streaming-video serving and delivery.}
SlackServe prioritizes low-slack streams with adaptive placement, parallelism,
and fidelity~\cite{xia2026adaptiveresourcemanagementquality}; TurboServe trades
chunk latency for GPU cost~\cite{jiang2026turboserveservingstreamingvideo};
StreamWise coordinates multimodal workflows~\cite{qiu2026streamwise}. Bitrate
adaptation, cloud gaming, and stream processors manage buffers, input-to-frame
delay, and keyed
state~\cite{huang2014buffer,mao2017pensieve,chen2011cloudgaming,carbone2015apache,carbone2017state,traub2019window,zeuch2019analyzing,delmonte2022slash,fernando2025enjima}.
AI Flow orchestrates collaborative device--edge--cloud
inference~\cite{AIFlow26,ShaoL26}, while generative transmission reuses
generative memory and state to balance compute, memory, and bandwidth in video
delivery~\cite{chen26}. TeleServe targets GPU serving, capping lookahead at
the slack budget and releasing RGB before cache commit to keep backlog and
state maintenance off the response path.

%% file: sections/07-conclusion.tex
\section{Conclusion}
\label{sec:conclusion}

TeleServe achieves low action-response latency while preserving playback
continuity for interactive action-conditioned world models. It bounds session
playout lookahead with a paired slack budget, decouples RGB release from
cache-writing commit, reschedules ready work at DiT step boundaries, and
combines dual-pipeline preparation overlap with cross-session cache-writing
batching. On four H100 GPUs across six workloads, TeleServe delivers
1.07--1.57$\times$ the per-session throughput of the strongest baseline
(11.84--11.98 FPS/session, 0.885--0.901 Q-CPR) while cutting p95 A2F-Vis by
1.20--1.40$\times$ on five workloads and 44.3$\times$ on \texttt{realistic};
two-node scaling widens these gains to 1.19--1.61$\times$ in throughput and
68.5$\times$ in p95 A2F-Vis, outperforming all SlackServe deadline settings.